\documentclass[twocolumn]{aastex631}

\AtBeginDocument{\renewenvironment{acknowledgments}{\section*{Acknowledgments}}{}}

\numlinesfalse
\AtBeginDocument{}
\usepackage{etoolbox}
\makeatletter
\AtBeginDocument{\patchcmd{\ltx@foottext}{\advance\hsize-18pt}{\advance\hsize-30pt}{}{\errmessage{Footnote width not set}}}
\makeatother
\usepackage{amsmath}
\usepackage{booktabs}
\usepackage{xcolor}

\renewcommand{\arraystretch}{1.12}

\shorttitle{Heuristics Rival Foundation Models for Galaxy Morphology}
\shortauthors{Ting}

\usepackage{needspace}
\newcommand{\dodoi}[1]{doi:~\href{https://doi.org/#1}{\nolinkurl{#1}}}
\begin{document}

\title{Heuristics Written by Language Models Rival Foundation Models for Galaxy Morphology}

\author[0000-0001-5082-9536]{Yuan-Sen Ting}
\affiliation{Department of Astronomy, The Ohio State University, 140 West 18th Avenue, Columbus, OH 43210, USA}
\affiliation{Center for Cosmology and AstroParticle Physics (CCAPP), The Ohio State University, Columbus, OH 43210, USA}
\affiliation{Max-Planck-Institut f\"ur Astronomie, K\"onigstuhl 17, D-69117 Heidelberg, Germany}
\affiliation{Asia School of Business, No. 1 \& 11, Jalan Dato Onn, 50480 Kuala Lumpur, Malaysia}

\begin{abstract}

Learned features replaced hand-built features of galaxy morphology, most recently in foundation models. The two were rarely compared with few labels. Features designed for galaxies were written by hand, so classifiers used few of them. Language-model agents designed a classifier without neural networks. It reads $256$ features of an image, each with a written definition. A Gaussian process converts them to Galaxy Zoo votes. Fitted to over $200\,000$ other galaxies, it compares a new image with $256$ of them. The votes answer nine yes-or-no questions of a tree that leads to the ten Galaxy10 DECaLS classes. Labelled training galaxies correct these answers. Before any label, the classifier holds $3760$ fitted values, over five orders of magnitude fewer than the largest AION-1 network and over four fewer than the largest GZ Evo network. With $32$ labels the catalogue class is among its first two choices for $89$ per cent of test galaxies, against $84$ for a probe of that network. Our cross-entropy is also lower. The tree and the votes give this lead and also help a network. From $128$ to $8192$ labels the classifier stays within about three points of this probe in top-2 accuracy. The agents' most elaborate version stays within one point of this probe. The classifier leads probes of AION-1 from $4$ to $4096$ labels. We show its code, features and example galaxies. For a task of known structure, written features are a second path beside learned ones, economical and open to inspection.
\end{abstract}


\section{Introduction}
\label{sec:intro}

Before deep learning, astronomers classified and measured their objects with features built by hand and with classical statistics. For galaxy images, morphology was quantified with indices such as the concentration and the asymmetry of the light \citep{abraham1996} and its clumpiness \citep{conselice2003}. The Gini coefficient and the second moment of the brightest pixels were added \citep{abraham2003,lotz2004}. Classifiers on up to a dozen quantities such as colours, axis ratios and concentrations separate early from late types well \citep{banerji2010,huertas2011}. Classifiers trained on visual classifications drew on a few thousand descriptors made for images in general \citep{shamir2009,kuminski2014,kuminski2016}. Each index has a definition that a reader can check against an image.

Deep learning changed this practice. A convolutional network learns its features from the pixels. Such networks reproduced the detailed answers of Galaxy Zoo \citep{dieleman2015}. In direct comparisons they classified more accurately than classifiers built on hand-built features \citep{dominguez2018,barchi2020}. The field moved to learned features \citep{huertas2023,ting2026}. These features have no written definition. The reasons of a network for a class are spread over millions to billions of weights. Foundation models take the practice further. A network is trained once on a large survey, with labels or without them \citep{bommasani2021,parker2024,smith2024,walmsley2024,parker2025}. A new task should then need only a probe, a small model fitted to the features of the network \citep{euclid2026}. In some cases a few hundred labelled examples are enough \citep{walmsley2022tools}. Both steps assume that learned features describe an image better than features that a person writes down.

Since then, most tests of this premise have compared networks with one another. A pretrained network is compared with a network trained on the task alone, or with a network pretrained on other data \citep{hayat2021,walmsley2024,mmu2024,parker2025}. Such a comparison shows that pretraining helps a network but leaves open whether the task needs one. Hand-built features are seldom part of it \citep[but see][]{yeganehmehr2026}. Learned and hand-built features have rarely been compared where labels are few \citep[but see][]{walmsley2022tools}, the regime that a foundation model is meant for. Features designed for galaxies must each be written and tested by hand, so classifiers have used few of them.

The phenomenology of galaxies has few components. A galaxy can have a bulge, a disc, a bar and spiral arms \citep{hubble1926,devaucouleurs1959}. We see the system at some inclination, at times with a companion or tidal debris. Galaxy Zoo \citep{lintott2008} turned this description into a decision tree \citep{willett2013}, which has eleven questions in its recent versions \citep{walmsley2022decals}. The labels on which morphology models are trained and tested are the answers to those questions, or classes built from them. Whether features written with that knowledge can match a foundation model on such a task is an open question.

Agents built on language models can now design, build and test a classifier of this kind as a whole. Such an agent proposes a feature or a model, implements it, tests it on data and revises it, for hours without supervision. Agents of this kind have searched for algorithms and heuristics in mathematics and machine learning \citep{romera2024,novikov2025,lu2024}. In astronomy they have fitted physical models to galaxy photometry \citep{sun2026} and improved algorithms of cosmology \citep{li2026}. Language models have also written features as programs, for tables \citep{hollmann2023}, for images and text \citep{poesia2025} and for medical photographs \citep{wang2026scafe}. Without neural networks or gradient descent, agents have built a classifier for ImageNet \citep{russakovsky2015} that is more accurate than AlexNet \citep{krizhevsky2012}\footnote{J.~Weng, ``Beating Neural Nets with Code'', \url{https://trinkle23897.github.io/beating-neural-nets/}}.

\begin{figure*}[t]
\centering
\includegraphics[width=\textwidth]{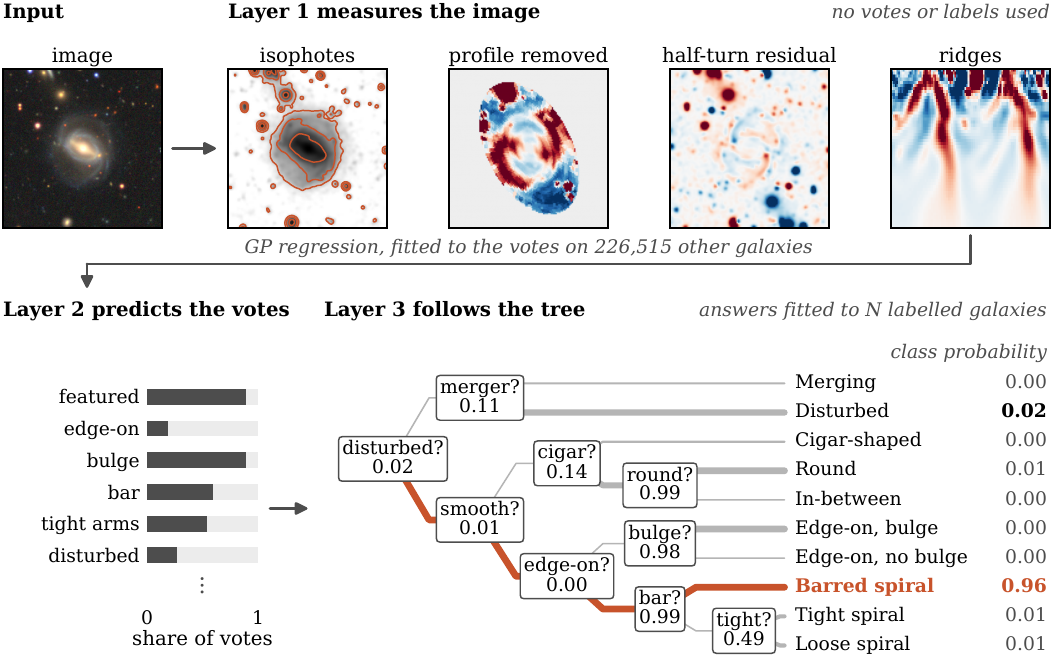}
\caption{The three layers of our classifier, applied to a barred spiral of the training set. Layer 1 computes $256$ features from maps of the image such as the four in the upper row (Section~\ref{sec:features}). In the three residual maps red marks an excess of light and blue a deficit. Layer 2, a Gaussian-process (GP) regression fitted to the votes on other galaxies, predicts $16$ vote fractions, from which the two sides of each question follow. The bars show six questions, each as the predicted share of votes for the answer named beside it. Layer 3 follows a fixed tree. Each box gives the probability of the answer yes, which leads to the upper branch, from answers fitted to the $N$ labelled training galaxies. The probability of a class is the product along its path. The first choice is in colour.}
\label{fig:schematic}
\end{figure*}

We test the approach on Galaxy10 DECaLS\footnote{\url{https://github.com/henrysky/Galaxy10}}, a benchmark of ten galaxy classes for which two families of foundation models have published results. The GZ Evo networks were trained on the votes of Galaxy Zoo volunteers, of which the project has collected more than a hundred million \citep{walmsley2024,walmsley2025evo}. \mbox{AION-1} was trained by self-supervision, without Galaxy Zoo votes, on more than two hundred million observations from five surveys \citep{parker2025}. We asked language models to build a classifier for this benchmark without neural networks or gradient descent. The classifier computes features of the image, converts them to the votes that Galaxy Zoo volunteers would give, and follows a tree of Galaxy Zoo questions to a class (Figure~\ref{fig:schematic}).

Like the networks, our classifier learns from data outside the benchmark. The conversion to votes is fitted to Galaxy Zoo votes on other galaxies, from a campaign on which the GZ Evo networks were also trained. It is then held fixed, like the weights of a pretrained network. The predicted votes answer each question of the tree. The labelled training galaxies of the benchmark correct these answers, which is the role that a probe plays for a network. We compare the classifier with the networks on identical sets of labelled training galaxies, from $4$ to $8192$ labels for GZ Evo and to $4096$ for AION-1.

\section{Data and Comparison Protocol}
\label{sec:data}

\subsection{Galaxy Zoo votes and the Galaxy10 DECaLS classes}
\label{sec:galaxy10}

Galaxy Zoo shows each image to volunteers and asks a tree of questions \citep{willett2013}. The first is whether the galaxy is smooth or featured, with a disc or other structure. A third answer marks a star or an artefact. Volunteers then judge the roundness of a smooth galaxy. For a featured galaxy the questions cover the edge-on view, the bar, the winding of the arms and the size of the bulge, each where it applies. A later question covers mergers and disturbances. Most galaxies are seen by a few to a few tens of volunteers. The catalogue records how many of them gave each answer \citep{willett2013,walmsley2022decals}.

Galaxy10 DECaLS is drawn from these catalogues and is distributed with the astroNN package \citep{leung2019}. It holds $17\,736$ colour images of $256\times256$ pixels in the $g$, $r$ and $z$ bands of the DESI Legacy Imaging Surveys \citep{dey2019}. A class is a combination of answers along the tree. An unbarred tight spiral, for example, is featured, is not seen edge on, has no bar and has tightly wound arms. Galaxy Zoo runs in campaigns, each with its own images and votes. Galaxy10 DECaLS combines the votes of Galaxy Zoo DECaLS with those of Galaxy Zoo 2. In Galaxy Zoo DECaLS the volunteers saw the DECaLS images \citep{walmsley2022decals}. In Galaxy Zoo 2 they saw shallower SDSS images \citep{willett2013,hart2016}.

Of the roughly $441\,000$ galaxies with these votes, Galaxy10 keeps about $18\,000$ on which the volunteers agree. Each class is defined by a minimum number of votes and by thresholds on the shares of its answers, mostly between $0.5$ and $0.9$. A barred spiral, for example, needs more than $80$ per cent of the votes for spiral arms and fewer than $20$ per cent for no bar. The classes are therefore set by thresholds on vote fractions, so two galaxies on either side of a threshold can differ by only a few votes.

\subsection{The vote set and the training, validation and test sets}
\label{sec:protocol}

Our classifier uses two sources of data. It learns to predict votes from the \emph{vote set}, $259\,283$ galaxies with votes from Galaxy Zoo DESI \citep{walmsley2023desi}, which extends Galaxy Zoo DECaLS to the DESI Legacy Imaging Surveys. We use the votes of its two latest campaigns, which ask the same questions. These galaxies come from the training split of the public GZ Evo catalogue \citep{walmsley2025evo}\footnote{\url{https://huggingface.co/datasets/mwalmsley/gz_evo}}, a pre-release version of which was used to train the GZ Evo networks \citep{walmsley2024}. Their images come from the same surveys as those of Galaxy10. We removed every entry within $60''$ of a Galaxy10 galaxy or with a near-identical thumbnail, so our classifier is never fitted to a vote on a Galaxy10 galaxy. We fit the second layer to $226\,515$ of these galaxies and check its predictions on the others.

About four in five of the galaxies of our training set lie within $60''$ of an entry of the full GZ Evo catalogue. The networks may have learned from the images and votes of benchmark galaxies.

Galaxy10 has no standard split, so all methods here share one split and one protocol. Galaxy10 also contains repeated images of the same galaxy. We group images that share pixels, lie within $5''$ of one another or have near-identical thumbnails, which leaves $17\,657$ groups that we treat as distinct galaxies. We split them at random into a training set of $12\,059$ galaxies, a validation set of $3530$ and a test set of $2068$. Validation galaxies guided the choices of the design. The test set gives the scores of this paper.

In one fit, a method reads the labels of $N$ galaxies drawn at random from the training set and then classifies the test set. The training label count $N$ doubles from $4$ to $8192$. All methods receive the same $N$ labelled training galaxies. We repeat each fit with $20$ random draws of these galaxies and report the mean score and its range over the draws.

The agents compared candidate designs by their scores on validation galaxies and on training galaxies outside the labelled draw. $N$ therefore counts the labels of one fit and leaves out those that the design work used. No part of the classifier is fitted to the test set or chosen from a score on it. AION-1 reads four-band images, which exist for about $45$ per cent of the galaxies of each set. The comparison with AION-1 uses these galaxies in the same way, with $N$ up to $4096$.

Each galaxy has one catalogue class. A method gives a galaxy ten class probabilities that sum to one. Its first choice is the class with the largest probability. We report three scores. The top-1 accuracy is the fraction of galaxies whose first choice is the catalogue class. The top-2 accuracy also accepts the class with the second largest probability. The third is the cross-entropy
\begin{equation}
L = -\frac{1}{M}\sum_{i=1}^{M}\ln P_i(c_i) ,
\label{eq:loss}
\end{equation}
where $M$ is the number of galaxies that are scored and $P_i(c_i)$ is the probability that the method gives to the catalogue class $c_i$ of galaxy $i$. A confident error costs more than an uncertain one, so the cross-entropy also tests the probabilities.

\subsection{The pretrained GZ Evo and AION-1 networks}
\label{sec:encoders}

\citet{walmsley2024} trained ConvNeXt networks \citep{liu2022} to predict the votes of the Galaxy Zoo campaigns together, and released them\footnote{\url{https://huggingface.co/mwalmsley/zoobot-encoder-convnext_large}, with its Nano and Base counterparts.}. We use the Nano, Base and Large networks. Each network maps an image to a vector of features. AION-1 \citep{parker2025} is a transformer trained by self-supervision to predict hidden parts of images, spectra and catalogue entries. We use its Base, Large and XL networks\footnote{\url{https://huggingface.co/polymathic-ai/aion-base}, with its Large and XL counterparts.}. \mbox{AION-1} reads four-band cutouts from the Legacy Surveys\footnote{\url{https://huggingface.co/datasets/astronolan/galaxy10-aion}} and returns a feature vector for each patch of an image. We average these vectors. For every network we then average the features of three views of each image, the original and two rotated and rescaled copies, one of them mirrored.

We keep the weights of the six networks as released. Fixed features with a light classifier are the form in which these networks are offered for new tasks with few labels \citep{walmsley2024,parker2025}. On the features of the $N$ labelled training galaxies we fit linear probes, the usual test of pretrained features. We fit eight of them, three ridge regressions onto the classes and five logistic regressions, each with a different strength of regularisation. A softmax function turns the outputs of a ridge regression into probabilities, with a scale fitted to the labelled galaxies. For each network, $N$ and score we report the test score of the probe with the best mean score on $1765$ galaxies of the validation set. On the training set a head with one hidden layer adds at most $0.6$ points of top-1 or top-2 accuracy to GZ Evo Large. Fine-tuning the GZ Evo networks gives nearly the same accuracy as a linear probe on this benchmark, with a few hundred labels or more \citep{walmsley2024}. Below, the name of a network stands for its probe.

\begin{figure*}[t]
\centering
\includegraphics[width=\textwidth]{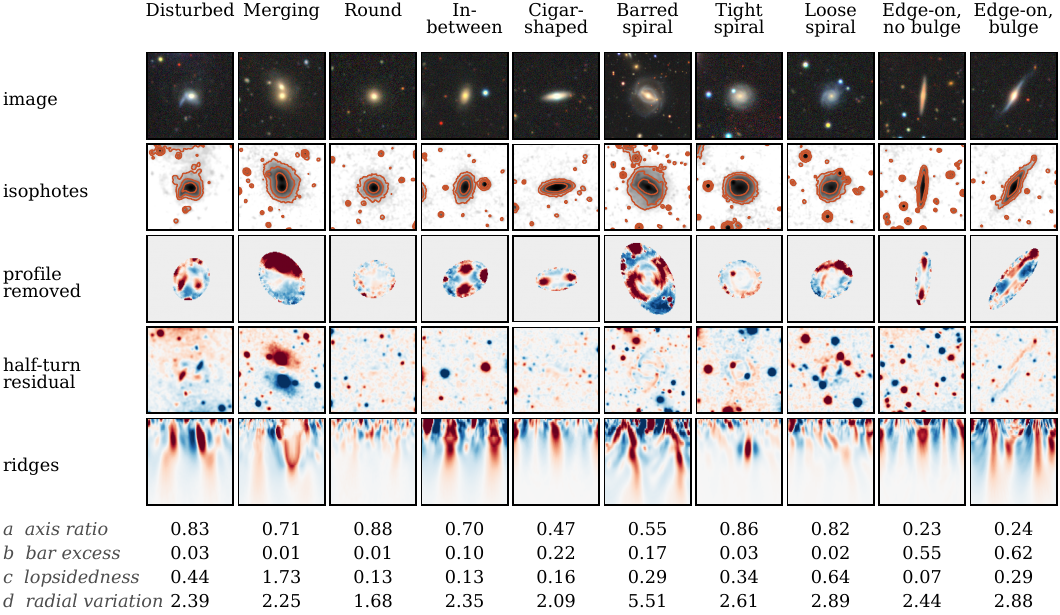}
\caption{The image and four maps of one training galaxy from each of the ten classes. From top to bottom are the image, three isophotes, the light relative to the median of its ring, the image minus its half turn (a rotation by $180^\circ$ about the centre), and the ridges of the light against angle and logarithm of radius (Section~\ref{sec:features}). The numbers a to d are four of the $256$ features, marked with the same letters in Figure~\ref{fig:features}. A disc seen edge on has thin isophotes, a bar leaves light along a line through the centre, and a disturbance leaves light after the half turn. The bar excess compares the light along the best such line with the light beside it. It is also high for a disc seen edge on, which its low axis ratio sets apart. Spiral arms appear as inclined stripes and raise the radial variation, the change along the radius of the light relative to the median of its ring. The lopsidedness measures the part of the residual that repeats once around the centre.}
\label{fig:classes}
\end{figure*}

\section{A Classifier Built on Features Designed by Language Models}
\label{sec:classifier}

Language-model agents built our classifier (Section~\ref{sec:authors}) under one constraint. Each quantity that the classifier computes from the pixels must have a written definition. The models fitted to these quantities must be classical statistical models, such as ridge regression and Gaussian processes (GPs), whose coefficients follow from the data in closed form or by a standard iteration. Neural networks, features from pretrained networks and training by gradient descent are excluded. The classifier is fitted to the vote set and the $N$ labelled training galaxies only.

The agents tested many features and models under this constraint. The design that they found effective follows the way in which the benchmark was made. Volunteers looked at an image, the catalogue recorded their votes, and thresholds on the votes gave the class. The classifier has one layer for each of these steps (Figure~\ref{fig:schematic}).
\begin{enumerate}
\setlength{\itemsep}{2pt}
\item \emph{Features.} The first layer computes $256$ numbers from the pixels. It reads no votes or labels.
\item \emph{Votes.} The second layer converts the features to the votes that volunteers would give. It is one GP regression, fitted to the vote set.
\item \emph{Classes.} The third layer follows a fixed tree of nine questions to the probabilities of the ten classes. Each question starts from the answer that the predicted votes give, which the $N$ labelled training galaxies of a fit correct.
\end{enumerate}
A galaxy is classified from its image without a vote. Appendix~\ref{app:code} prints the code and all values fitted before any label.

\subsection{First layer: features of the image}
\label{sec:features}

Every feature is a number read from a map of the image. Figure~\ref{fig:classes} shows four maps for one galaxy of each class. The first layer places the centre at the point about which the core is most symmetric under a half turn, a rotation by $180^\circ$. It then traces two or three isophotes, at fractions of the peak brightness with a floor set by the sky noise. The isophotes give the size, the axis ratio and the orientation of the galaxy. Radii are in units of this size and most maps are read along the ellipse of the galaxy, so that the features depend little on the apparent size and the inclination of a galaxy. On the training set a ridge classifier on the candidates keeps its top-1 accuracy when the images to be classified are enlarged by a quarter, whereas with a grid of one fixed size it loses about two points.

The layer then subtracts the radial profile of the light, either as a smooth model of a disc and a bulge or as the median of each ring. The residual holds the arms, the bar, companions and tidal debris. A second residual, the image minus its own half turn, keeps the light that has no counterpart on the opposite side, which is the signature of a disturbance. The last map draws the residual from the ring medians against angle and logarithmic radius and subtracts from each point the mean at nearby angles. The subtraction keeps narrow ridges such as arms and weakens a broad oval. Arms are usually described as logarithmic spirals \citep{davis2014}, which appear in this map as straight inclined lines.

\begin{table}[!tb]
\centering
\caption{The candidate features of the first layer and the $256$ that our classifier keeps, by family.}
\label{tab:families}
\small
\setlength{\tabcolsep}{1pt}
\begin{tabular*}{\columnwidth}{@{\extracolsep{\fill}}llrr@{}}
\toprule
Family & Quantity & Written & Kept\\
\midrule
Light profile & disc, bulge, bands & $430$ & $38$\\
Companions & detached light, peaks & $199$ & $10$\\
Bar & light layers, lines & $224$ & $12$\\
Winding of the arms & spirals, crossings & $1026$ & $79$\\
Spiral fit, symmetry & arm model, residual & $2009$ & $48$\\
Arcs and edges & arcs, tilt of edges & $1608$ & $69$\\
\midrule
All families & & $5496$ & $256$\\
\bottomrule
\end{tabular*}
\end{table}

The features fall into six families (Table~\ref{tab:families}), many of which descend from the classical indices. The light profile gives the sizes and the brightness of the disc and the bulge, and the mean light, colour and residual in radial bands. The companion features describe detached regions of excess light by their summed excess, area and distance from the centre. They also describe second peaks by their brightness, their distance and the light that bridges them to the galaxy. The bar features measure the elongation of layers of brightness. They also find a straight line of excess light through the centre that stops at the same radius on both sides. They record its excess, its half-length and the drop of the excess past its ends. The winding of the arms is the strength of angular harmonics of the residual from the smooth model along spirals of fixed pitch, in both senses of winding. It also counts how often a ray or a ring crosses an arm.

Two families go beyond the classical indices. One fits a bar and arms to the residual from the smooth model, with one winding rate for each band of radius, and predicts each band from the other bands. The winding rate is the cotangent of the pitch angle. The features of this family are the winding rates, the drop in the squared residual of a band when the arms are added, and the light that remains, split into the part that keeps its sign under a half turn and the part that changes it. The other finds connected bright arcs in a polar map of the light, at four levels of contrast above the median of each ring, and records their extent. It also records the directions of edges in polar maps of the light and of the colour.

\begin{figure*}[t]
\centering
\includegraphics[width=\textwidth]{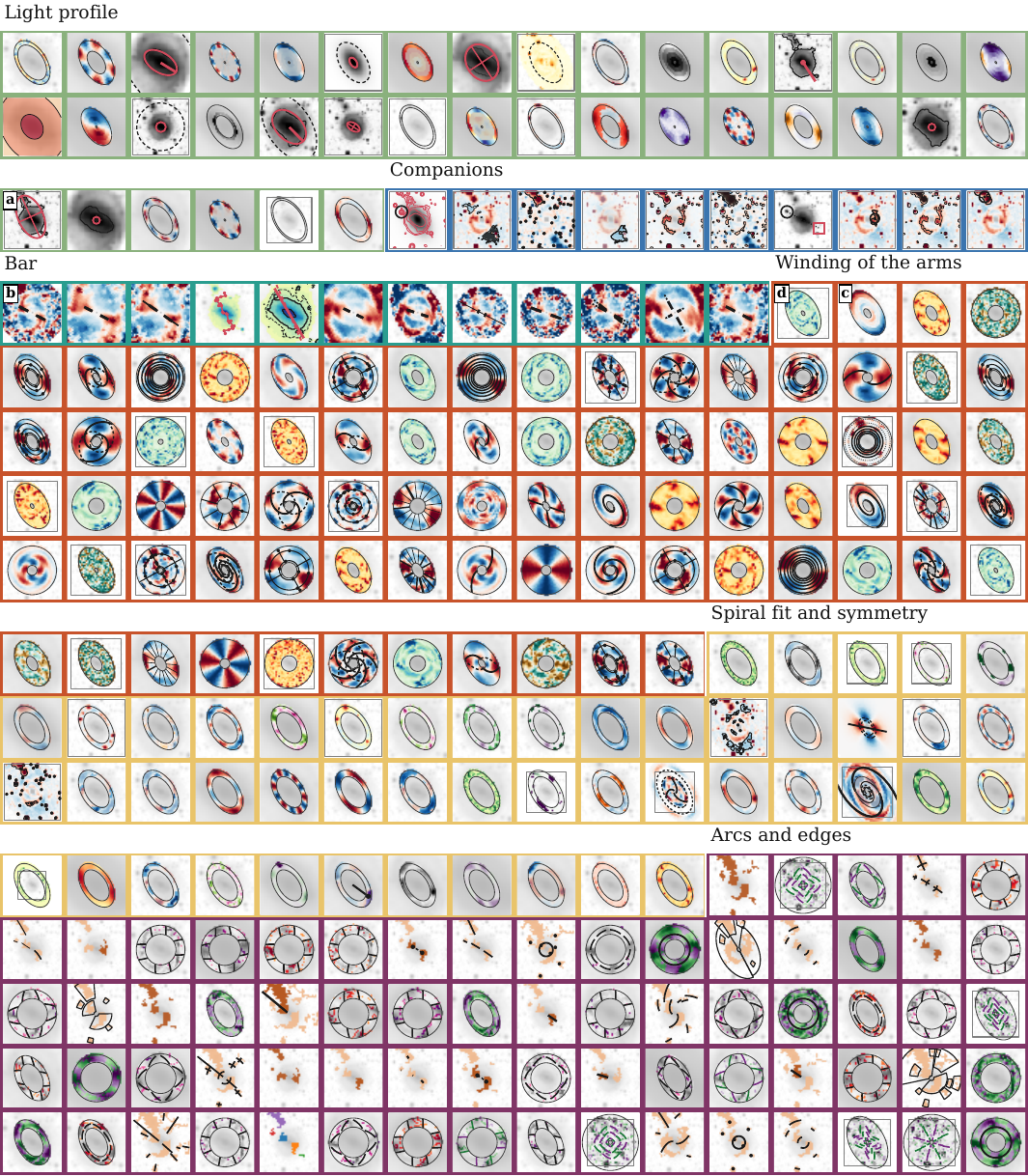}
\caption{All $256$ features of our classifier, each drawn for the barred spiral of Figures~\ref{fig:schematic} and \ref{fig:classes}. A cell shows the map that a feature reads, or a component or model of it, on a colour scale of its own. It marks the part that the feature uses, such as a band of radius, a spiral of fixed pitch or a bright region. A thin grey square marks the edge of the image where a cell extends well past it. The frames give the families of Table~\ref{tab:families}. The letters mark the four features whose values Figure~\ref{fig:classes} lists.}
\label{fig:features}
\end{figure*}

A family is a short list of definitions, each evaluated at many radii, angles, pitches or light levels. In this way the agents wrote $5496$ candidate features. Our classifier keeps the $256$ that a forward selection on the vote set ranks first (Section~\ref{sec:votes}). On the training set a classifier with $256$ features chosen in this way is as accurate as one with all $5496$. One with $64$ loses up to two points of top-2 accuracy. Section~\ref{sec:size} shows other sizes on the test set. Figure~\ref{fig:features} illustrates each of the $256$ on the map that it reads.

The later layers read the $256$ features in a scaled form. For a galaxy $x$ with features $r_i(x)$,
\begin{equation}
z_i(x) = \frac{1}{\tau_i}\,\mathrm{asinh}\!\left[\frac{r_i(x)-\bar r_i}{\Delta_i}\right] , \qquad i=1,\ldots,256 ,
\label{eq:scaled}
\end{equation}
where $\bar r_i$ and $\Delta_i$ are the mean and the spread of feature $i$ over $49\,152$ galaxies of the vote set. The inverse hyperbolic sine compresses extreme values, and its argument is first limited to $\pm12$. The scales $\tau_i$ give the vector $z(x)\in\mathbb{R}^{256}$ a mean squared length of one.

\subsection{Second layer: from features to votes}
\label{sec:votes}

A feature such as the pitch of the arms still has to become the answer to a Galaxy Zoo question. The second layer learns this conversion from the vote set, in which each galaxy has both features and votes. Its targets are $16$ vote fractions $v_t(x)$, two or three for each of the seven Galaxy Zoo questions that the third layer uses. Each is the fraction of all volunteers of a galaxy who gave one answer, or either of two answers such as a minor or a major disturbance. For the bar and for the winding, half of the votes for the middle answer go to each of two fractions. The two fractions of the edge-on question, yes and no, need not add to one, because only the volunteers who had answered that the galaxy is featured were asked it.

The effect of a feature on the votes depends on the other features. An axis ratio of one third can mark a disc seen edge on in a featured galaxy and a cigar shape in a smooth galaxy. A sum of separate effects of single features cannot express this. The second layer therefore uses GP regression \citep{rasmussen2006}, which predicts the votes of a galaxy from the votes of galaxies with similar features. The similarity of two galaxies $x$ and $x'$ is the kernel
\begin{equation}
k(x,x') = \tfrac{1}{2}\,z(x)\cdot z(x') + \tfrac{1}{2}\exp\!\left[-\lvert z(x) - z(x')\rvert^{2}\right] .
\label{eq:kernel}
\end{equation}
The linear term gives each feature the same effect on the votes in every galaxy. The Gaussian term is largest for two galaxies with the same features and falls towards zero as they differ. This term lets the effect of a feature depend on the kind of galaxy. Its width follows from the scaling of $z$ (Equation~\ref{eq:scaled}).

A GP that compares a galaxy with every galaxy of the vote set is too large to fit. The second layer uses a standard sparse form \citep{rasmussen2006}, in which $m=256$ example galaxies $x_e$ represent the whole set. The layer predicts the fraction $v_t$ of a galaxy as
\begin{equation}
\hat v_t(x) = b_t + \sum_{e=1}^{m}\alpha_{et}\,k(x,x_e) .
\label{eq:gp}
\end{equation}
The constants $b_t$ and the coefficients $\alpha_{et}$ are fitted to the vote set in closed form, by least squares with the penalty $\sum_t \alpha_t^{\top} K \alpha_t$, where $\alpha_t$ holds the coefficients of fraction $t$ and $K$ is the kernel matrix of the example galaxies. The fit gives the posterior mean of the sparse GP, which is also the prediction of kernel ridge regression in the same form. The $16$ vote fractions are correlated, because the fractions of one question split the same volunteers. The layer therefore keeps only the ten combinations of the fractions, each divided by its spread, in which the fit reduces the squared error most. The coefficients are then $\alpha=AB$, with $A\in\mathbb{R}^{256\times10}$ and $B\in\mathbb{R}^{10\times16}$.

Two forward selections on the vote set choose the features and the example galaxies. The first chooses the $256$ features among the $5496$ candidates (Table~\ref{tab:families}). It starts from none and adds at each step the candidate that most lowers the error of a ridge regression onto the $16$ vote fractions. The second chooses the $256$ example galaxies by the same rule applied to the GP, among $4096$ galaxies drawn in near-equal numbers from the ten vote classes. The vote class of a galaxy is the class that its votes reach down the tree, with weak bars counted as bars. The vote classes are far from balanced. Smooth galaxies are more than half of the vote set, and edge-on discs without a bulge are one per cent. Every fit of the first two layers therefore weights each galaxy inversely to the frequency of its vote class, so that the ten classes count equally.

The first two layers hold $4\times256 + 10\times(256+16) + 16 = 3760$ fitted values. Each feature contributes four values, its place among the candidates and its $\bar r_i$, $\Delta_i$ and $\tau_i$. The GP also stores the $65\,536$ feature values of its example galaxies, which are measured rather than fitted. The second layer predicts the vote fractions from each of the three views that the networks read, limits each to the range from zero to one and averages the three. The third layer reads these averages and the mean features of the three views.

\begin{figure*}[t]
\centering
\includegraphics[width=\textwidth]{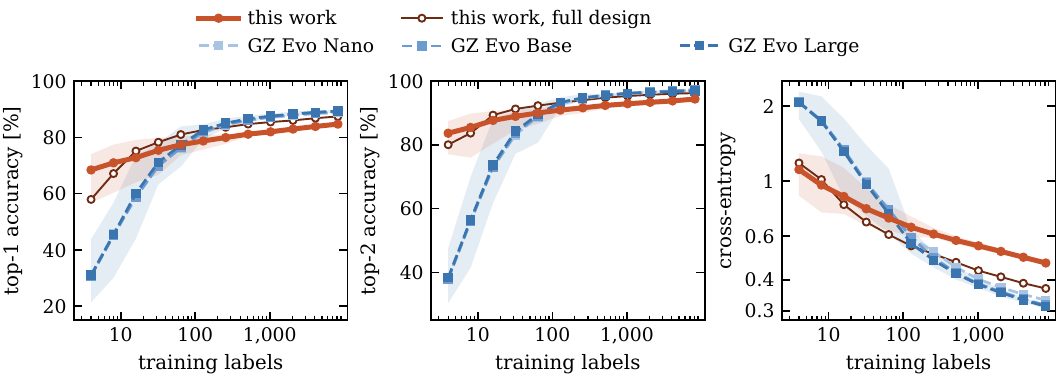}
\caption{Top-1 accuracy, top-2 accuracy and cross-entropy on the test set against the number of training labels, for our classifier, the full design of this work (open symbols, Appendix~\ref{app:ladder}) and the best linear probes of the three GZ Evo networks, whose lines overlap. Bands show the range over random draws of the labelled training galaxies, for our classifier and for GZ Evo Large. Our classifier has the better value of all three scores up to $32$ labels. From $128$ labels GZ Evo Large leads, and the full design stays within one point of it in top-2 accuracy.}
\label{fig:scaling}
\end{figure*}

\subsection{Third layer: the tree of questions}
\label{sec:questions}

The ten classes of Galaxy10 are the leaves of a binary tree of nine yes-or-no questions (Figure~\ref{fig:schematic}). Seven Galaxy Zoo questions supply the nine, since the questions on merging and on roundness each give two. After a first question on disturbance, the tree follows the main branches of the Galaxy Zoo tree. The third layer gives each question $j$ a probability $p_j(x)$ of the answer yes. The probability of a class is the product of the probabilities of the answers along its path,
\begin{equation}
P(c\mid x) = \prod_{j\in{\rm path}(c)} p_j(x)^{a_{cj}}\,[1-p_j(x)]^{1-a_{cj}} ,
\label{eq:path}
\end{equation}
where $a_{cj}$ is $1$ if class $c$ lies on the yes branch of question $j$ and $0$ if it lies on the no branch.

The classes of Galaxy10 are set by thresholds on the Galaxy Zoo votes (Section~\ref{sec:galaxy10}). The second layer predicts these votes from the image by a relation learned from other galaxies. The prior answer $s_j(x)$ applies the known relation between the votes and the classes. The $N$ labelled training galaxies of a fit then correct it, in the role that a probe plays for a network. They set its threshold and its width, and they train a learned answer $o_j(x)$ that compares a galaxy with similar labelled galaxies. A logistic model combines the two,
\begin{equation}
p_j(x\mid\lambda,\gamma) = \sigma\!\left[\lambda\gamma\,s_j(x) + (1-\lambda)\,o_j(x)\right] ,
\label{eq:logistic}
\end{equation}
where $\sigma$ is the logistic function, $\lambda$ is the weight of the prior answer and $\gamma$ is its sharpness. In a fit, the layer uses only the images and classes of the $N$ labelled galaxies, as the probe of a network does, and the image of each galaxy that it classifies.
\begin{itemize}
\setlength{\itemsep}{2pt}
\item \emph{Prior answer} $s_j(x)$. Let $\hat v_j^{+}$ and $\hat v_j^{-}$ be the predicted votes of a galaxy for yes and for no, each one of the $16$ vote fractions or the total of two. Their contrast $d_j=(\hat v_j^{+}-\hat v_j^{-})/(\hat v_j^{+}+\hat v_j^{-})$ runs from $-1$ for a unanimous no to $+1$ for a unanimous yes. The threshold of the catalogue need not lie at an even split of the votes, so the labelled galaxies place the threshold and the width,
\begin{equation}
s_j(x) = \tanh\!\left[\frac{d_j(x)-\bar d_j}{w_j}\right] ,
\label{eq:prior}
\end{equation}
where $\bar d_j=\tfrac12(\bar d_j^{+}+\bar d_j^{-})$ and $w_j=\max[\tfrac12(\bar d_j^{+}-\bar d_j^{-}),\,0.18]$, with $\bar d_j^{+}$ and $\bar d_j^{-}$ the mean contrasts of the labelled galaxies on the yes and the no branch. The floor keeps $s_j$ from becoming a step when the two means are close. Each mean includes one artificial galaxy with a contrast of $+0.5$ for yes or $-0.5$ for no, so a class without a labelled example can still be reached.
\item \emph{Learned answer} $o_j(x)$. A galaxy tends to share the class of the labelled galaxies that resemble it. Two GP regressions on the labelled galaxies $x_i$ measure the resemblance with one kernel $\kappa$. It is three quarters of a Gaussian on the $16$ predicted vote fractions plus one quarter of a Gaussian on the $256$ features, with each input standardised over the labelled galaxies. The first follows the tree and corrects the prior answer of each question where similar labelled galaxies depart from it,
\begin{equation}
u_j(x) = s_j(x) + \sum_{i}\beta_{ij}\,\kappa(x,x_i) ,
\label{eq:learned}
\end{equation}
where the sum runs over the labelled galaxies that reach question $j$, those whose class lies on one of its branches. The coefficients $\beta_{ij}$ are fitted to the labelled answers minus the prior answers, with a labelled answer of $+1$ for yes and $-1$ for no. The logistic function of each scaled $u_j$ and the product along each path give probabilities of the ten classes. The second regression skips the tree and predicts the ten classes directly, and a softmax of its scaled outputs gives a second set of class probabilities. The learned answer $o_j(x)$ is the log odds of yes under the geometric mean of the two sets.
\item \emph{Weight and sharpness.} The best balance of the two answers depends on $N$ and on the question. The probability $p_j(x)$ is therefore the average of $p_j(x\mid\lambda,\gamma)$ over the $36$ pairs of $\lambda\in\{0,0.2,0.4,0.6,0.8,1\}$ and $\gamma\in\{1,2,3,4,6,8\}$, each weighted by the likelihood that it gives to the catalogue answers of labelled training galaxies that its fit did not see. For this the labelled galaxies are split into two halves, and the answers of each half are predicted from a fit to the other.
\end{itemize}

The prior answer carries the classifier with few labels, and the learned answer adds most of the gain with more. On the training set with four labels, the prior answers alone nearly reach the top-2 accuracy of the whole classifier, $83$ per cent. With the vote contrasts set to zero, the whole classifier falls to $27$ per cent. From $1024$ labels the prior answers alone score five to seven points lower. GZ Evo also learned from Galaxy Zoo votes, but its probe starts without a prior answer. Given the same structure, GZ Evo Large also gains with few labels (Section~\ref{sec:why}).

A fit with $N$ labels gives the third layer at most $15N+354$ values. A labelled galaxy has one $\beta_{ij}$ for each of the at most five questions on its path and ten coefficients in the second regression. The other $354$ are $\bar d_j$, $w_j$ and the $36$ weights of each question, the ten class means of the second regression, and one scale on the outputs of each regression, chosen by cross-validation on the $N$ labelled training galaxies.

The third layer is the hardest part of the classifier to follow. The agent found it by combining standard parts over many trials, and each part stays because it helps. On the training set, removing the average over the $36$ pairs, either learned regression or either half of the kernel costs $0.4$ to $2.9$ points of top-2 accuracy at some number of labels.

\begin{figure*}[t]
\centering
\includegraphics[width=\textwidth]{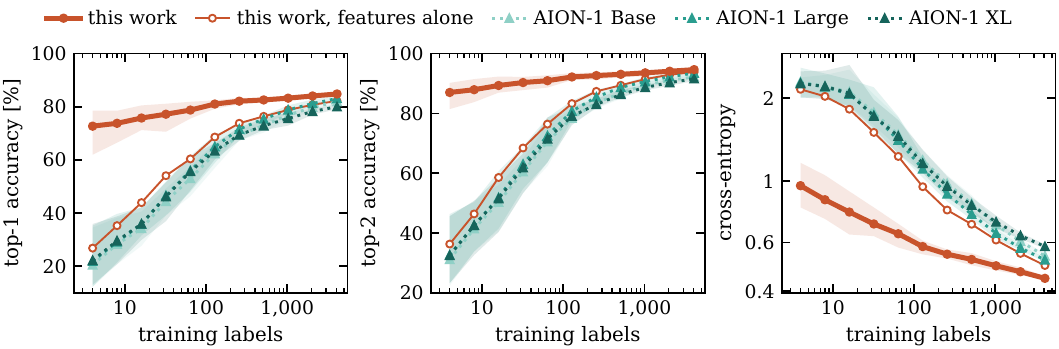}
\caption{The three scores against the number of training labels, for our classifier and the best linear probes of AION-1 Base, Large and XL. The open symbols show our $256$ features alone, read by the same probes without the predicted votes. AION-1 reads four-band images, which exist for $5347$ training and $948$ test galaxies. The labels and the scores come from these galaxies. Our classifier reads three-band images of the same galaxies. It leads the three AION-1 networks in all three scores at every number of labels. Our features alone give a higher top-2 accuracy and a lower cross-entropy than those of AION-1.}
\label{fig:aion}
\end{figure*}

\subsection{The role of the language models}
\label{sec:authors}

GPT-6.3 Astra worked as an autonomous agent and consulted Claude Fable 5.2 in text from the command line. The author set the constraint, the benchmark and the networks to match, and allowed the use of the GZ Evo catalogue. The design came from the agent, which chose to predict the Galaxy Zoo votes, found that the classes of the benchmark are set by thresholds on those votes, and treated the task question by question. It wrote the features, chose the targets of the second layer, built the tree of questions and designed the third layer. For each idea it implemented a feature or a model and tested it against a criterion that it had fixed before it scored the trial.

The first design of the agent was large, with tens of thousands of features and $6.6\times10^{7}$ fitted values (Appendix~\ref{app:ladder}). Under the direction of the author, Claude Fable 5.2, Claude Opus 5.5 and Claude Opus 5.6 then audited the code and the sets for leakage, prepared the comparison and reduced the design. They removed one part at a time on the training set, measured the cost of each removal, and then ranked the features and the example galaxies to find how few suffice.

\section{Results}
\label{sec:results}

\subsection{Accuracy against the number of training labels}
\label{sec:gzevo}

\begin{figure*}[t]
\centering
\includegraphics[width=\textwidth]{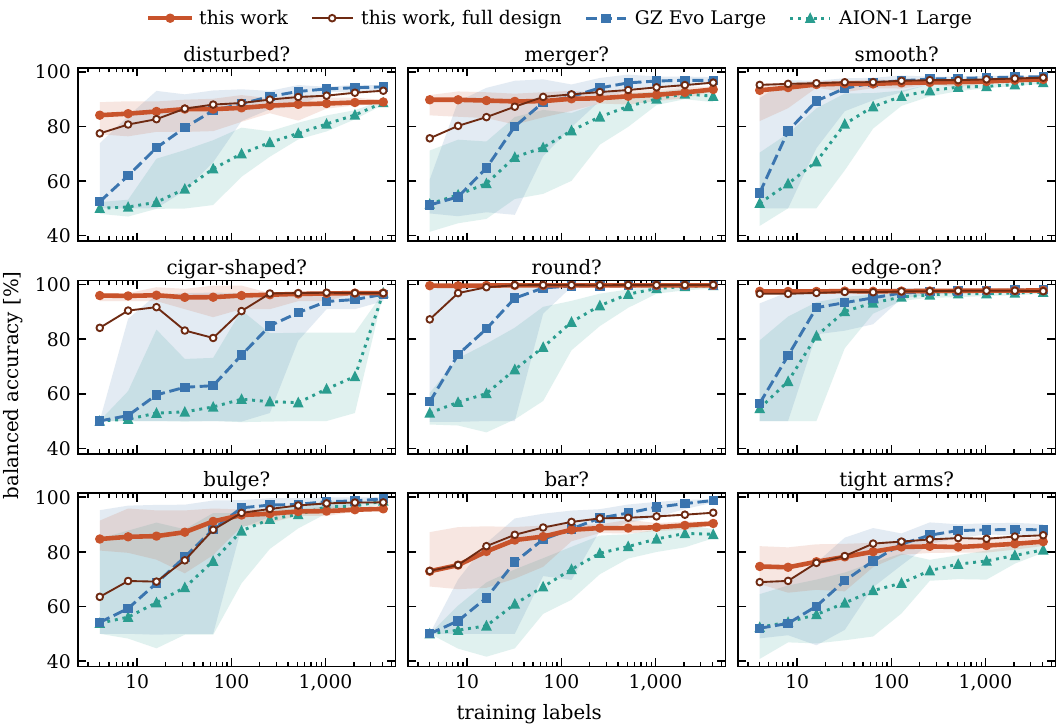}
\caption{Balanced accuracy on each of the nine questions of the tree against the number of training labels, for our classifier, the full design of this work (open symbols) and the linear probes of GZ Evo Large and AION-1 Large with the best top-1 accuracy. The training and test galaxies are those of Figure~\ref{fig:aion}. Up to $32$ labels our classifier leads both networks on every question. From $256$ labels GZ Evo Large leads by about three to eight points on the bulge, the disturbance, the merger, the bar and the winding of the arms, and the full design reduces this lead.}
\label{fig:questions}
\end{figure*}

Figure~\ref{fig:scaling} compares the methods from $4$ to $8192$ labels. With $16$ labels the top-2 accuracy of our classifier is $88$ per cent and that of GZ Evo Large is $74$. Up to $32$ labels our classifier has the better value of all three scores, with more than four orders of magnitude fewer fitted values. From $128$ labels GZ Evo Large has the better values, with a nearly constant gap from $256$ to $8192$ labels of about three points in top-2 accuracy, five in top-1 accuracy and $0.15$ in cross-entropy. \citet{parker2025} report a top-1 accuracy of $89.6$ per cent on this benchmark for Zoobot, a network trained on Galaxy Zoo votes. Our probe of GZ Evo Large reaches $89.3$ per cent with $8192$ labels on our split.

A classifier of this kind with more features and more layers rivals the best network from $4$ to $8192$ labels. The open symbols in Figure~\ref{fig:scaling} show the most elaborate version that the agents built, the full design of Appendix~\ref{app:ladder}. It leads GZ Evo Large up to $64$ labels. With more labels it stays within one point of this network in top-2 accuracy and within about two points in top-1 accuracy. With $8192$ labels its cross-entropy is $0.37$ and that of GZ Evo Large is $0.31$. We present the small classifier because its features are few and each is open to inspection, which makes a classification interpretable.

\begin{figure*}[t]
\centering
\includegraphics[width=\textwidth]{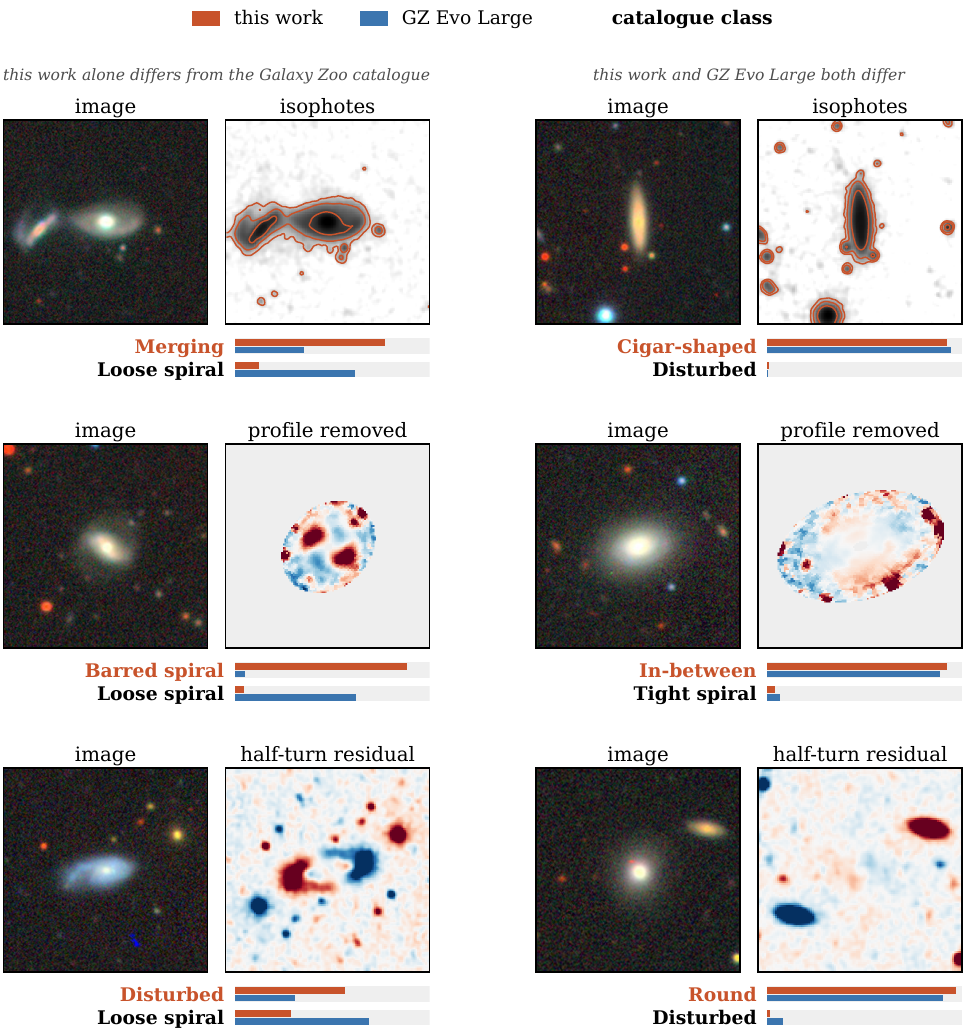}
\caption{Six galaxies on which our classifier differs from the Galaxy Zoo catalogue, each with its image and a map of its structure. The bars give the probabilities that our classifier and GZ Evo Large assign to the class chosen by our classifier (upper pair) and to the catalogue class (lower pair). In the left column only our classifier differs from the catalogue, whose class is its second choice. In the right column GZ Evo Large makes the same choice as our classifier. The maps show structure that supports the choice of our classifier. On the left they show a shared outer isophote (top), two bright patches where the ends of a bar would be (middle) and a strong half-turn residual in the outer light (bottom). On the right they show an elongated outline (top), no clear spiral arms (middle) and a weak half-turn residual (bottom).}
\label{fig:gallery}
\end{figure*}

\subsection{Comparison with AION-1}
\label{sec:aion}

AION-1 learned by self-supervision from several surveys, so this comparison tests features learned without Galaxy Zoo votes. Our classifier leads AION-1 Base, Large and XL in all three scores from $4$ to $4096$ labels (Figure~\ref{fig:aion}). It has over four orders of magnitude fewer fitted values than AION-1 Base and over five fewer than AION-1 XL. The lead over the best AION-1 network falls from about $50$ points in top-1 accuracy with $4$ labels to about two with $4096$.

\citet{parker2025} report top-1 accuracies of $84$ to $87$ per cent for these networks on this benchmark, two to seven points above our linear probes with $4096$ labels. They train a small non-linear head on several thousand labelled galaxies of their own split. An independent test with three-band images finds a linear probe and a non-linear head of AION-1 within one point of each other on this benchmark \citep{mastandrea2026}, so the difference points to the larger labelled set, the split or the cutouts.

Part of this lead may come from the votes to which our classifier is fitted. To compare the inputs alone, we fit the same probes to our $256$ features, without the predicted votes and the tree. On these features the probes have a higher top-2 accuracy and a lower cross-entropy than on those of the best AION-1 network from $4$ to $4096$ labels. On our features the top-1 accuracy is higher up to $512$ labels and within one point from $1024$ to $4096$.

\Needspace*{4\baselineskip}
\subsection{Accuracy on each question of the tree}
\label{sec:byquestion}

We score each question of the tree separately (Figure~\ref{fig:questions}), with the share of the class probabilities on a branch as the probability of that answer. The score is the balanced accuracy, the average of the accuracy on the galaxies whose catalogue answer is yes and the accuracy on those whose answer is no, so a rare answer counts as much as a common one.

Up to $32$ labels our classifier leads GZ Evo Large on every question. From $256$ labels the two are within about $1.5$ points of each other on the smoothness, the edge-on view and whether a smooth galaxy is round, whereas GZ Evo Large leads by about three to eight points on the bulge, the disturbance, the merger, the bar and the winding of the arms. The overall distribution of light, which the classical indices were designed to measure, decides the first three. The other five depend on smaller, fainter or more varied structure, for which formulae that fit all galaxies are harder to write. Our classifier leads AION-1 Large on every question up to $512$ labels. With more labels AION-1 Large leads on the bulge by one to three points.

The full design reduces these differences with further features and GPs. From $256$ labels it is about four points more accurate than our classifier on the bar and two to four points more accurate on the disturbance, the merger, the bulge and the winding of the arms. On the smoothness, the roundness and the edge-on view the two differ by less than one point. Where GZ Evo Large still leads, the lead is at most about three points, except on the bar, where it reaches $4.5$.

The agent made a similar breakdown on the training set to decide where to refine its design. Because the bar and the winding together gave about half of the difference in cross-entropy between its classifier and GZ Evo, it added GPs that predict only the strength of these two structures (Appendix~\ref{app:ladder}).

Cigar-shaped galaxies are a few per cent of the smooth galaxies, so many small sets of training labels contain none. Here our classifier leads GZ Evo Large from $4$ to $4096$ labels. Up to $64$ labels the lead exceeds $30$ points. Our predicted votes on the roundness answer this question without a labelled example.

\begin{figure*}[t]
\centering
\includegraphics[width=\textwidth]{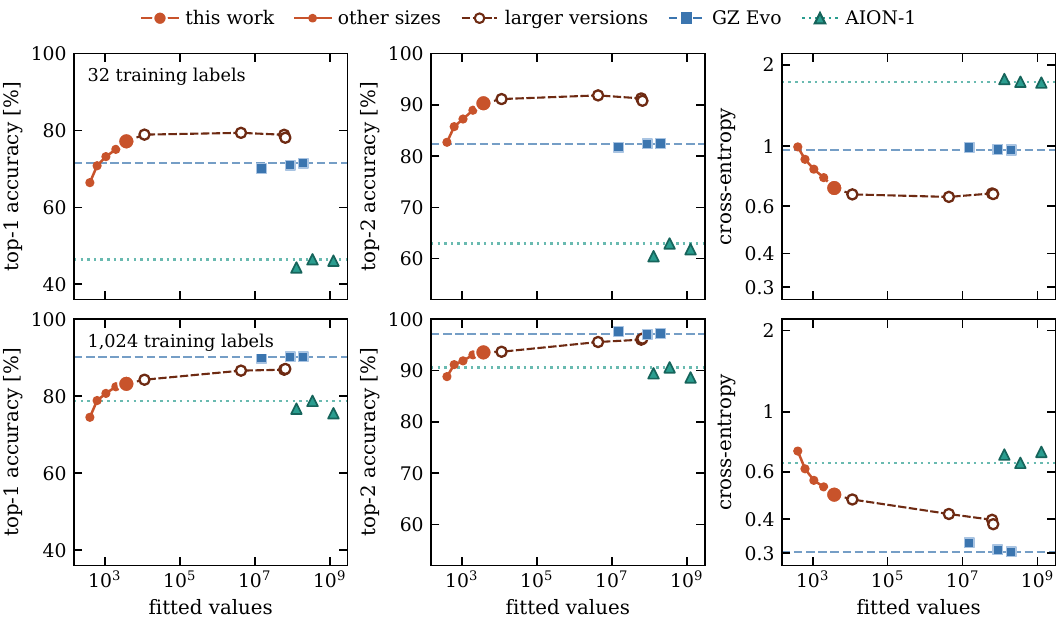}
\caption{The three scores against the number of values fitted before any label, with $32$ training labels (upper row) and $1024$ (lower row). All systems are scored on the $948$ test galaxies with four-band images of Figure~\ref{fig:aion}, so that AION-1 can be compared. The large filled circle is our classifier. The small filled circles are the same fit with $16$ to $128$ features and as many example galaxies. The open circles are four larger versions, from left to right (Appendix~\ref{app:ladder}): the same GP with $1024$ example galaxies, GPs on about $16\,000$ features fitted to the votes of five sets of Galaxy Zoo questions, the same GPs with more vote targets, and the full design with further GPs. Squares and triangles mark the three GZ Evo and the three AION-1 networks at their numbers of weights. The dashed and dotted lines extend the scores of GZ Evo Large and AION-1 Large across each panel.}
\label{fig:size}
\end{figure*}

\subsection{Disagreements with the catalogue classes}
\label{sec:errors}

The class in the Galaxy Zoo catalogue is uncertain for a galaxy near a threshold on the vote fractions or for one classified from shallower images. We count disagreements on the test set for fits with $8192$ training labels. Where only our classifier differs from the catalogue, the catalogue class is its second choice in $71$ per cent of cases, as expected near a threshold. Where our classifier differs from the catalogue, GZ Evo Large makes the same choice in $39$ per cent of cases. The two methods read different features of the images, so their agreement suggests that the catalogue class of such a galaxy is uncertain. Both learned from Galaxy Zoo votes and could share an error.

Six selected galaxies show structure behind such choices (Figure~\ref{fig:gallery}). In the left column our classifier differs from both the catalogue and GZ Evo Large. The catalogue calls all three loose spirals. Our classifier chooses merging for the top galaxy, whose outer isophote also encloses a companion. For the middle galaxy it chooses a barred spiral. Without the light profile, two bright patches remain where the ends of a bar would be. For the bottom galaxy it chooses disturbed, since its outer light is lopsided. In the right column GZ Evo Large agrees with our classifier, and both call the bottom galaxy round. The catalogue calls it disturbed, but its light is nearly unchanged by a half turn.

Each map shows only part of the evidence that the classifier weighs. A choice that neither the catalogue nor GZ Evo Large shares can still be meaningful, since it rests on structure that explicit formulae measure. A network trained on the votes may also learn preferences of the volunteers that match no visible structure. Our classifier, however, differs from the catalogue for $15$ per cent of the test galaxies and GZ Evo Large for $11$. Part of the difference comes from errors of our classifier, where the $256$ features miss structure that the network finds.

\subsection{Accuracy against the number of fitted values}
\label{sec:size}

To compare sizes we count the values of each system that are fitted before any label of the benchmark is read, which are the weights of a network and the $3760$ values of the first two layers of our classifier. For AION-1 we count only the weights that process an image. The probe of a network and the third layer of our classifier are fitted to the same labelled training galaxies. We leave both out, so that the count compares how each method extracts features or predicted votes from an image. The probe of GZ Evo Large has at most about $1.5\times10^{4}$ weights. With its third layer our classifier has at most $4.6\times10^{3}$ values for $N=32$ and $2.0\times10^{4}$ for $N=1024$, still four orders of magnitude fewer than GZ Evo Large. A fully connected network with one hidden layer of $14$ units on the $256$ features has about as many weights as our heuristic-based classifier has fitted values.

The smaller versions in Figure~\ref{fig:size} are the same fit with fewer features and example galaxies. The version with $16$ features and $16$ example galaxies has $400$ fitted values. It leads the three AION-1 networks in all three scores up to $128$ labels. With $32$ labels its top-2 accuracy is $83$ per cent. Each doubling of both numbers adds one to three points, up to $90$ per cent for our classifier.

The larger versions add example galaxies, features, Galaxy Zoo campaigns, vote targets and GPs (Appendix~\ref{app:ladder}). With $32$ labels they raise the top-2 accuracy of our classifier on the galaxies of Figure~\ref{fig:size} by at most about $1.5$ points. With $1024$ labels the top-2 accuracy rises from $94$ per cent for our classifier to $96$ for the full design, and the cross-entropy falls from $0.49$ to $0.38$. From $1024$ labels the two versions make the same first choice for about nine in ten training galaxies. These galaxies give about half of the gain in cross-entropy, because the full design assigns a higher probability to their catalogue class. The further features and GPs thus leave most classes unchanged and make the probabilities more certain, at the cost of $6.6\times10^{7}$ fitted values in place of $3760$.

\section{Discussion}
\label{sec:discussion}

\subsection{Building heuristics with language models}
\label{sec:harness}

The components of our classifier have existed for decades, such as ellipses fitted to isophotes \citep{jedrzejewski1987}, spiral curves fitted to arms \citep{kennicutt1981} and Gaussian processes \citep{rasmussen2006}. The obstacle was the number of trials needed to extend them to many features and to choose, join and tune them for each question. An agent can now design and run those trials.

Galaxy morphology is too complex for the classical indices alone but not for a few hundred written features. For a classical baseline we measured $18$ quantities on the training set, the five classical indices in each of the three image channels, the axis ratio and two colours. With $8192$ labels a random forest reaches a top-2 accuracy of $74$ per cent with these quantities and $92$ per cent with our $256$ features. R.~Sutton\footnote{``The Bitter Lesson'', \url{http://www.incompleteideas.net/IncIdeas/BitterLesson.html}} drew a lesson from the history of AI research, that methods that scale with computation overtake those built on human knowledge. With language models, writing knowledge as explicit features can also draw on computation.

The task of this paper is also a test of the language models. Benchmarks for these models in astronomy score answers to questions on the literature \citep{ting2025astromlab}, the reproduction of published analyses \citep{ye2025replication} and the writing of programs to process and plot astronomical data \citep{joseph2025}. More recent benchmarks score the models that an agent builds, for gravitational waveforms \citep{islam2026} and for planetary orbits \citep{liu2026stargazer}. Building interpretable classifiers has also been proposed as a test of coding models \citep{kumar2026}. Here an agent receives the data, a constraint and a network to match, and it returns a classifier whose inputs an astronomer can inspect.

\subsection{Reading the classifier}
\label{sec:inspect}

Each of the $256$ inputs of our classifier is a named quantity. Figure~\ref{fig:features} shows the part of the map that each one reads. A person can look at the $256$ example galaxies (Appendix~\ref{app:examples}). A predicted vote is a weighted comparison with them. A disagreement with the catalogue, such as those of Figure~\ref{fig:gallery}, can be traced to a question, to the vote fractions behind its prior answer and to the features that change them. In principle the classifier can thus be deciphered, most readily by an agent that reads every definition and tests each part.

Reading the classifier in full is harder than reading its inputs. The kernel compares a galaxy with each example galaxy on all $256$ features at once, so a predicted vote is more than a weighted sum of named features. An explanation of a network must first interpret its neurons, whereas here it starts from defined features.

\subsection{The role of the task structure}
\label{sec:why}

Our classifier and GZ Evo learned from the same source, the Galaxy Zoo votes. GZ Evo predicts the votes during training, but its probe receives only a vector of features. The probe must find the directions that separate the ten classes, with about three examples per class when $32$ galaxies are labelled. Our classifier keeps the tree and gives an answer to each question. Each answer already separates two sets of classes, so a few labelled galaxies are enough to adjust the boundaries. A small labelled set also often lacks an example of some class, such as the cigar-shaped galaxies in Figure~\ref{fig:questions}. With $32$ labels the test galaxies of such classes account for more than half of our lead over GZ Evo Large in top-1 accuracy.

Two tests on the training set separate the effect of this structure from that of the features. In the first, a linear probe reads our $256$ features without the votes and the tree. With $32$ labels it reaches $65$ per cent top-2 accuracy, against $84$ for the probe of GZ Evo Large and $87$ for our classifier, so the lead comes from the features, the votes and the tree together. In the second, GZ Evo Large receives the structure of our classifier. A ridge regression fitted to a sample of the vote set mapped its features to the $16$ vote fractions, in place of our first two layers. With four labels this version reached $87$ per cent top-2 accuracy, where the probe of the same network reached $36$ and our classifier $83$. From $256$ labels its top-2 accuracy is within half a point of that of the probe.

The agent thus found more than features. By treating the task question by question, it built a structure that lets written and learned features use the votes before any label is read.

\subsection{Scope of the comparison}
\label{sec:limits}

On this task the features that AION-1 learned give a probe no clear advantage over our written features, even without the predicted votes (Section~\ref{sec:aion}). AION-1 is trained once for many surveys and tasks. Its largest network was trained on $288$ GPUs for $3.5$ days \citep{parker2025}, whereas an agent designed the features for this one task in about a day. For a well-defined task, written features can be an economical start, while a foundation model remains the broader tool.

The comparison covers one benchmark, whose task has a known structure and hundreds of thousands of galaxies with votes. All methods are tested within their training distribution. Foundation models are also meant to transfer outside it, although the evidence for such transfer in astronomy is still scarce \citep{zhaoting2026}.

\section{Conclusion}
\label{sec:conclusion}

Deep learning replaced hand-built features of galaxy images with learned features. Because each feature designed for galaxies had to be written and tested by hand, classifiers used few of them. Whether many such features could match learned ones was rarely tested. We asked agents built on language models for a classifier of galaxy morphology without neural networks. They wrote thousands of named features, kept the $256$ that best predict the votes of Galaxy Zoo volunteers, and joined them to a tree of Galaxy Zoo questions through Gaussian-process regressions. These predict the votes from $256$ example galaxies and correct the answers with the labelled training galaxies.

On Galaxy10 DECaLS the classifier is more accurate than the largest GZ Evo network up to $32$ labels. From $128$ to $8192$ labels it is at most about three points behind this network in top-2 accuracy. The most elaborate version that the agents built is at most one point behind. The classifier leads the AION-1 networks in all three scores from $4$ to $4096$ labels. Its $256$ features alone, without predicted votes, give a linear probe a higher top-2 accuracy and a lower cross-entropy than these networks do. Before any label our classifier has $3760$ fitted values. The GZ Evo and AION-1 networks have $10^{7}$ to $10^{9}$ weights.

For galaxy morphology, an agent can write down and select the features that carry most of the accuracy. Each input of the classifier has a definition, and each predicted vote decomposes into comparisons with example galaxies. Its size may also suit telescopes in space that classify images on board, where memory and power are limited. Written features are a second path beside learned ones, economical and open to inspection.

Many tasks in astronomy have a compact physical description, such as galaxy morphology, the types of variable stars and supernovae, the parameters of stellar spectra and photometric redshifts. We expect that written heuristics can rival a foundation model on many of them. With language models, astronomy can work with physically defined features in numbers that were too large to write and test by hand.

\begin{acknowledgments}
We thank Anning Gao for useful discussions. The author set the question, the constraint and the benchmark, directed the comparison, and takes responsibility for the content. GPT-6.3 Astra (OpenAI) designed and built the first classifier, its tests and most of its analysis code, consulting Claude Fable 5.2 (Anthropic). Under the direction of the author, Claude Fable 5.2, Claude Opus 5.5 and Claude Opus 5.6 (Anthropic) reduced the design to the classifier of this paper. The author wrote the outline and the argument of the paper. The Claude models turned this outline into a first text. The author then revised every section, including its narrative, structure, phrasing and naming, to make the paper as accessible as its content allows. Some parts, such as the third layer of the classifier, remain hard to follow because they record the heuristics that the agent found, which are the subject of this paper. The Galaxy10 DECaLS data set is built on Galaxy Zoo and the DESI Legacy Imaging Surveys. We thank the Galaxy Zoo volunteers, whose votes made both our classifier and the GZ Evo networks possible.
\end{acknowledgments}

\software{NumPy \citep{harris2020}, SciPy \citep{virtanen2020}, scikit-learn \citep{pedregosa2011}, Matplotlib \citep{hunter2007}, Astropy \citep{astropy2022}, OpenCV \citep{bradski2000}}

\bibliographystyle{aasjournal}
\bibliography{references}

\appendix

\section{The code}
\label{app:code}

\begin{figure*}[p]
\centering
\includegraphics[width=\textwidth]{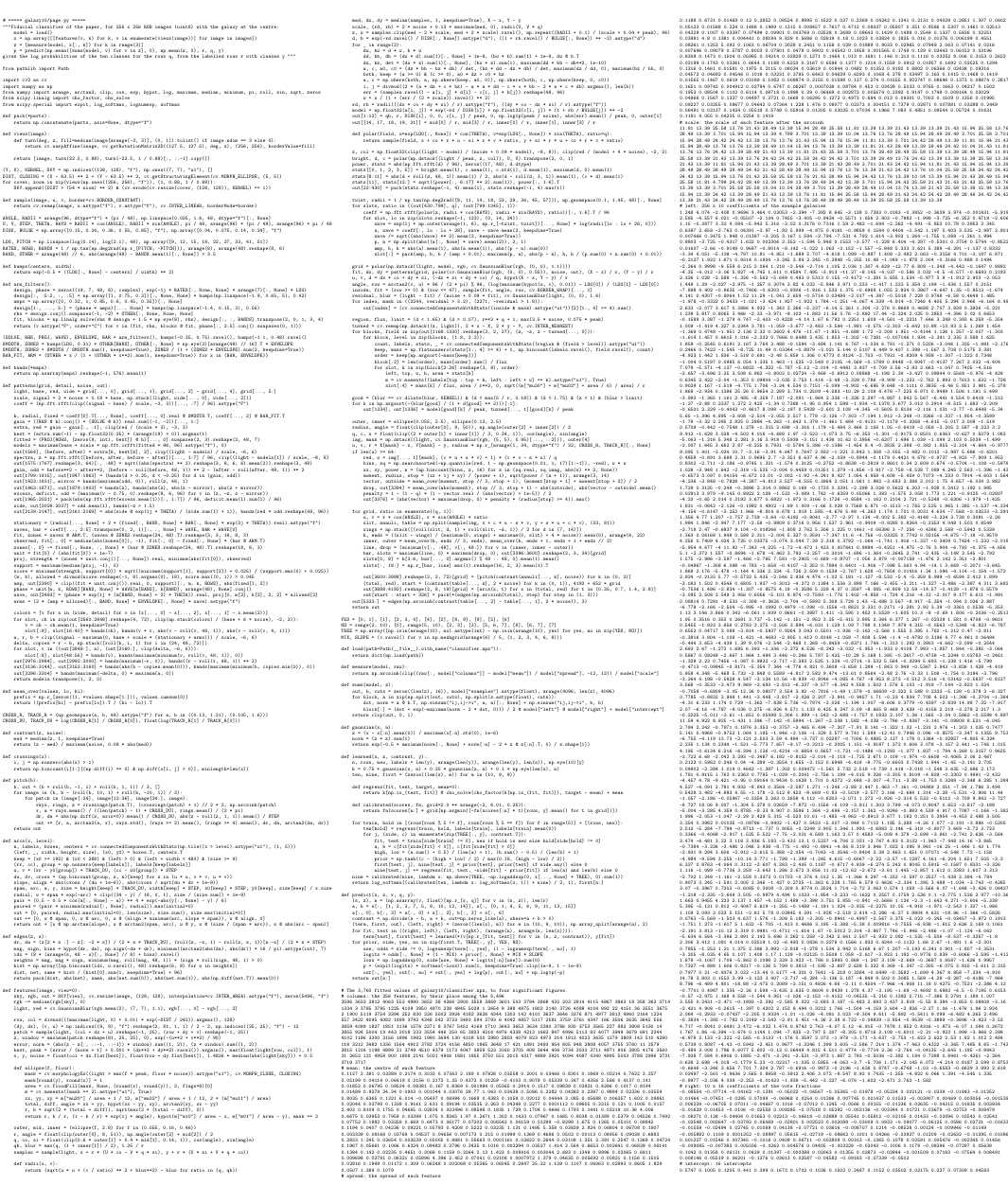}
\caption{The code of our fiducial classifier and the $3760$ values fitted before any label. A reader or a language model can read the whole algorithm and, with the feature values of the example galaxies, rebuild the classifier. The fitted values follow the code, to four significant figures.}
\label{fig:code}
\end{figure*}

Figure~\ref{fig:code} is the complete code of our fiducial classifier, from the pixels of an image to the probabilities of the ten classes, in $305$ lines of Python. Each of the $256$ features is written out from the pixels with NumPy and the standard image operations of OpenCV, such as smoothing and interpolation. The code calls no package for galaxy morphology and no pretrained model. It is a shortened copy of the code that gave our results, reduced to the $256$ features that the classifier reads. On every image that we tested, the two give the same numbers to the last bit.

As a test, we gave Claude Opus 5.5 the PDF of this page alone. It returned the code and the $3760$ printed values without an error and described the algorithm in its own words. With the feature values of the $256$ example galaxies, this page in principle makes a code repository unnecessary. We provide one all the same, at \url{https://github.com/tingyuansen/galaxy10-hl}.

\section{The example galaxies}
\label{app:examples}

\begin{figure*}[t]
\centering
\includegraphics[width=\textwidth]{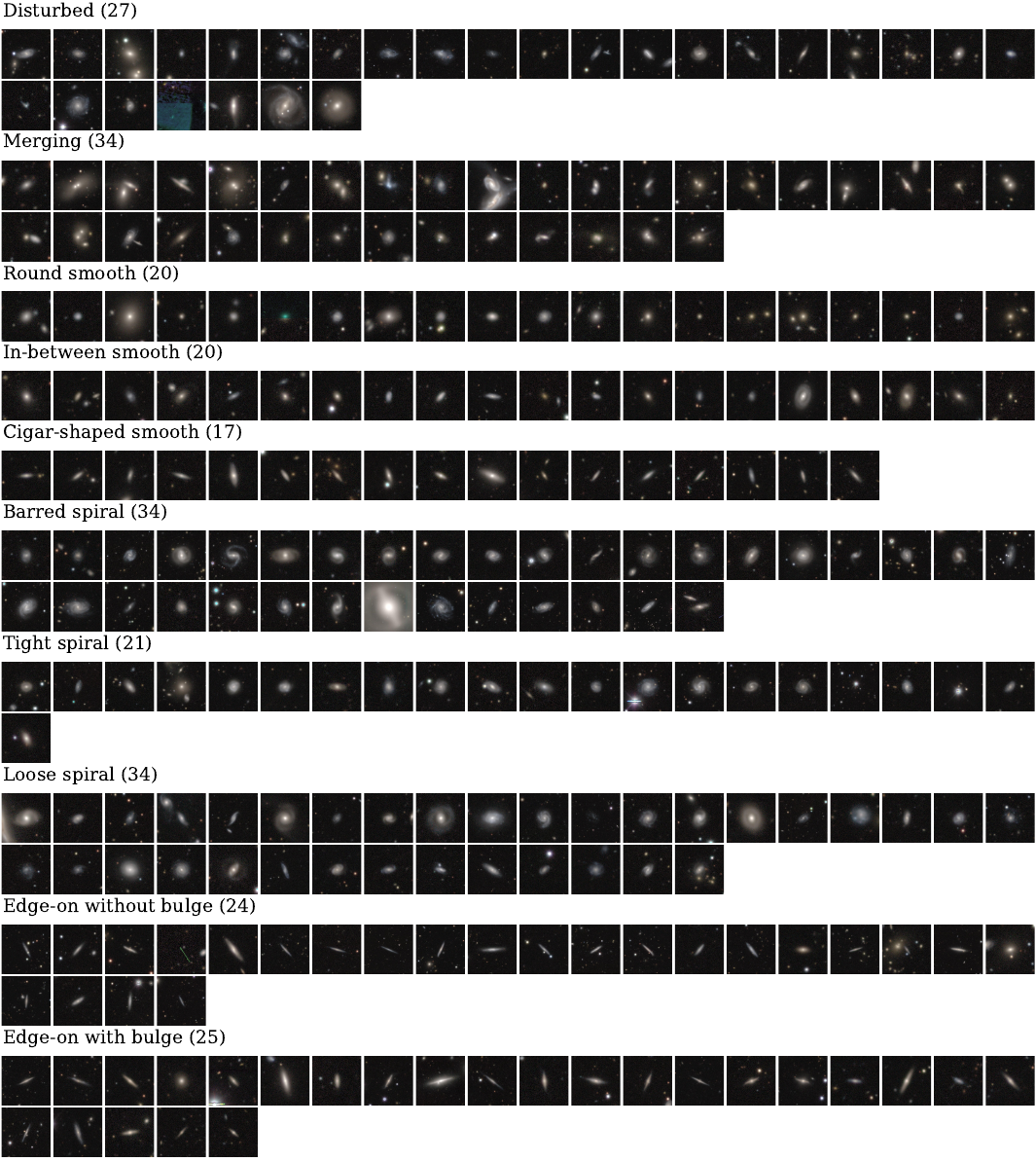}
\caption{The $256$ example galaxies of the second layer, grouped by the class to which their votes lead, with the number in each class. The Gaussian process predicts the votes of a new galaxy from its similarity to each of these galaxies on the $256$ features.}
\label{fig:examples}
\end{figure*}

The galaxies of Figure~\ref{fig:examples} are the points that the GP stores. It predicts the votes of a new galaxy from its similarity to these $256$, which stand in for the $226\,515$ galaxies of the fit. Four times as many example galaxies change the test scores little (Table~\ref{tab:ladder}), so $256$ already represent the vote set well.

The example galaxies come from the vote set, so none is a Galaxy10 galaxy. The selection starts from near-equal numbers of candidates in the ten classes that the votes define. A reader can inspect every galaxy with which the classifier compares a new image.

\section{Larger versions of the classifier}
\label{app:ladder}

Table~\ref{tab:ladder} lists five versions of the classifier by size, from our fiducial classifier to the most elaborate version that the agents built. The paragraphs below describe the components that each step adds.

{\setlength{\tabcolsep}{3.5pt}
\begin{deluxetable}{llrrrr}[ht!]
\tablecaption{Five versions of the classifier in order of size, on the test set.\label{tab:ladder}}
\tablehead{\colhead{Version} & \colhead{Added components} & \colhead{Fitted values} & \multicolumn{2}{c}{Top-2 accuracy [\%]} & \colhead{Cross-entropy}\\
\colhead{} & \colhead{} & \colhead{} & \colhead{$32$ labels} & \colhead{$8192$ labels} & \colhead{$8192$ labels}}
\startdata
Fiducial classifier & $256$ features, $256$ example galaxies & $3760$ & $88.9$ & $94.4$ & $0.47$\\
More example galaxies & $1024$ example galaxies & $1.1\times10^{4}$ & $90.1$ & $94.4$ & $0.46$\\
More features & about $16\,000$ features, five sets of questions & $4.3\times10^{6}$ & $91.5$ & $95.6$ & $0.42$\\
More vote targets & products of pairs of vote fractions & $6.1\times10^{7}$ & $91.2$ & $96.2$ & $0.40$\\
More GPs (full design) & a second set of GPs, a classifier on the image & $6.6\times10^{7}$ & $91.3$ & $96.2$ & $0.37$\\
\hline
GZ Evo Large & linear probe & $2.0\times10^{8}$ & $84.3$ & $96.9$ & $0.31$\\
\enddata
\end{deluxetable}}

\emph{More example galaxies.} The GP compares a galaxy with $1024$ example galaxies in place of $256$, on the same features. A new galaxy then has closer matches among the examples, which helps mostly with few labels.

\emph{More features.} The first layer supplies the named features of every family except the arcs and edges, $3888$ in all, and two further sets that have no simple names. One describes small patches of the image by their edges and colours and summarises them with a Fisher vector \citep{perronnin2010}, relative to a dictionary of patch types fitted to images of the vote set. The other describes the global structure, with isophotes at ten light levels and the curvature of luminous ridges. Our classifier learns from the votes of the two latest campaigns of Galaxy Zoo DESI, which ask the same questions. This version adds the votes of its two earliest campaigns, of Galaxy Zoo 2 and of the two campaigns on Hubble images \citep{willett2017,simmons2017}, which ask other questions. In all it uses $484\,424$ galaxies and predicts $212$ vote quantities. Further GPs predict the strength of the bar and of the winding of the arms, as the probability of each of five equal ranges (Section~\ref{sec:byquestion}). This step gives the largest gain of the table.

\emph{More vote targets.} The GPs of each campaign also predict the products of pairs of vote fractions, which describe how the votes vary together. They compare a galaxy with about $10^{4}$ example galaxies. The learned term of the tree becomes a GP classifier on the predicted votes and four families of features.

\emph{More GPs.} This is the most elaborate version that the agents built. Its code is in the repository of Appendix~\ref{app:code}. A second set of GPs is fitted to the votes of Galaxy Zoo DESI without the sparse approximation. A second classifier in the tree reads about $10^{4}$ features of the image directly. A last step corrects the ten class probabilities with a regression on their errors for the labelled galaxies.

With $8192$ labels each of the last three steps lowers the cross-entropy, while the last two multiply the fitted values by fifteen and add less than one point of top-2 accuracy. The smallest version thus holds most of the accuracy, and the larger versions show what further features and GPs add. The full design has a third of the fitted values of GZ Evo Large.

\end{document}